\documentclass[journal,onecolumn
]{IEEEtran}
\usepackage[noadjust]{cite}
\usepackage{enumitem}
\usepackage{amsmath,amssymb,amsthm}
\newtheorem{thm}{Theorem}[section]
\newtheorem{lemma}[thm]{Lemma}
\newtheorem{prop}[thm]{Proposition}

\newtheorem{cor}[thm]{Corollary}

\newtheorem{exampl}[thm]{Example}
\newtheorem{dfn}[thm]{Definition}
\newtheorem{remark}[thm]{Remark}

\DeclareMathOperator{\cost}{cost}
\DeclareMathOperator{\rspan}{rowspan}

\begin{document}
\title{Skip Cost in MDS Array Codes: Lower Bounds and High-Rate Zero-Skip-Cost Repair}
\author{
	\IEEEauthorblockN{Zhiyu Yuan\IEEEauthorrefmark{1} and Gennian Ge\IEEEauthorrefmark{2}}

	\IEEEauthorblockA{\IEEEauthorrefmark{1}School of Mathematical Sciences, Capital Normal University, Beijing 100048, China. Email: yzhiyu\_pku@pku.edu.cn}

	\IEEEauthorblockA{\IEEEauthorrefmark{2}School of Mathematical Sciences, Capital Normal University, Beijing 100048, China. Email: gnge@zju.edu.cn}

}
\maketitle{}
\begin{abstract}
In an erasure-coded storage system, a failed node can be repaired using data read from surviving nodes. A key challenge in designing efficient distributed storage systems is minimizing the skip cost when repairing failed nodes, which measures the contiguity of the packets accessed at helper nodes during the repair process.

We study the read patterns used by repair schemes with constant repair matrices in several existing MDS array codes. We consider the largest per-helper skip cost across all systematic-node repairs and give a lower bound on its minimum over all common packet orderings. For these read patterns, the bounds show that even the best common packet ordering leaves a substantial worst-case per-helper skip cost. For Construction A of Zhang et al., we also determine the minimum average total skip cost over all common orderings, summing over helpers for each repair and averaging over systematic-node failures. Moreover, inspired by the zigzag construction of Zhang et al., we develop a grouping framework and use it to construct a family of MDS array codes with optimal rebuilding and zero skip cost for systematic-node repair at asymptotic rate $3/4$, though our method requires a characteristic-two field of size exponential in the code length. For $M=4$, this asymptotic rate is proven to be optimal in our $(k+1)$-helper repair model with constant repair matrices.

\end{abstract}
\section{Introduction}
\IEEEPARstart{D}{istributed} storage systems (DSSs) have become ubiquitous and play an essential role in modern data infrastructure. For example, Windows Azure Storage uses erasure coding to provide durability with lower storage overhead than replication \cite{huang2012erasure}. Since storage nodes can fail, effective redundancy mechanisms are essential to ensure data durability and system reliability.

Maximum distance separable (MDS) codes are widely employed in distributed storage systems because they provide the maximum failure tolerance for a given storage overhead. In particular, MDS array codes extend conventional MDS codes by dividing each node's stored data into multiple smaller symbols. An $(N,k,M)$ MDS array code maps $kM$ information symbols, organized into $k$ blocks of $M$ symbols each, to $N$ coded blocks, which are then distributed across $N$ storage nodes, each storing $M$ symbols. The original file can be recovered from any $k$ surviving nodes, allowing the system to tolerate up to $(N-k)$ node failures. The parameter $M$ is called the \emph{subpacketization level} of this code. When describing access during repair, we call each stored symbol a packet.

An important problem in such systems is how to efficiently repair a failed node. A fundamental metric for evaluating the efficiency of a repair scheme is the \emph{repair bandwidth}, defined as the total amount of information downloaded during repair from the participating surviving nodes, called \emph{helper nodes}. For example, if $\beta$ symbols are downloaded from each of $d$ helper nodes to repair a failed node, then the repair bandwidth is $d\beta$. The \emph{cut-set bound} established by Dimakis et al.~\cite{dimakis2010network} states that, for an MDS array code and $k\le d\le N-1$, this bandwidth is at least $\gamma^*(d)=dM/(d-k+1)$. A scheme that attains this bound achieves \emph{optimal repair} for the specified helpers.

However, minimizing repair bandwidth alone does not necessarily guarantee efficient repair in practical systems. Another important metric is the \emph{I/O cost}, which measures the total number of packets accessed at the helper nodes during repair. A helper may read several packets to compute a single transmitted symbol, so the I/O cost can exceed the repair bandwidth~\cite{tamo2014access}. In \emph{uncoded repair}, each helper forwards the packets it reads without further computation. Following Zhang et al.~\cite[Definition~1]{zhang2026zigzag}, we call this direct-access property \emph{optimal access}. If the total download also meets the cut-set bound, the scheme achieves both optimal access and optimal repair. Following Zhang et al.~\cite[Definition~2]{zhang2026zigzag}, the \emph{rebuilding ratio} is the largest fraction of a helper's stored packets read in any systematic-node repair, maximized over failures and their helpers. We say a scheme achieves \emph{optimal rebuilding} when this ratio attains the lower bound $1/(d-k+1)$, which equals $1/2$ for $d=k+1$.

Besides the amount of data accessed, the physical arrangement of the packets within each helper node also plays a crucial role in repair performance. In practical storage systems, especially those using hard disk drives (HDDs), the performance difference between sequential and random reads can be substantial. This is because HDD access involves mechanical operations such as disk rotation and head seeking, which take additional time when the required packets are scattered across different disk locations. Even on solid-state drives (SSDs), which have no mechanical seek delay, reducing the fragmentation of repair reads can shorten read time~\cite{ma2024repair}. Consequently, reducing the amount of data accessed does not necessarily minimize the time needed for repair. This distinction has been observed in studies of fragmented access during repair~\cite{ma2024repair,zhang2026zigzag}.

To investigate the contiguity of packet reads, Liu and Zhang~\cite{liu2024family} introduced \emph{access-friendly repair}, in which each helper directly transfers packets from a consecutive interval.

Subsequently, Chee et al. \cite{chee2024repairing} introduced a quantitative measure of access non-contiguity called \emph{skip cost}, which counts the number of unaccessed positions between the first and last accessed packets. A repair scheme has zero skip cost if the packet positions read at every helper node form a consecutive interval. Thus, zero skip cost guarantees sequential access and, when combined with uncoded repair, ensures the access-friendly property. In this way, skip cost provides a quantitative measure of access fragmentation and extends the study of access-friendly repair to schemes that may inevitably involve non-contiguous data accesses.

A related measure of read fragmentation is the number of I/O operations, which Ma et al.~\cite{ma2024repair} studied in the context of Clay codes. If each contiguous run is retrieved in one read, this measure counts the runs accessed when reading packets from helper nodes during repair.
\subsection{Related work}

Several constructions, as discussed by Liu and Zhang~\cite{liu2024family}, achieve access-friendly repair at small subpacketization. Examples at $M=r=n-k$ include HashTag erasure codes (HTECs), elastic transformation (ET) codes, and RTGE codes~\cite{kralevska2018hashtag,tang2023balancing,rawat2018mds}. A helper that transfers either a single packet or its entire contents incurs zero skip cost. 

Liu and Zhang \cite{liu2024family} constructed a family of $(n,n-r,r^2)$ MDS array codes with uncoded, sequential-access repair for every node. Their construction partitions storage nodes into groups and carefully designs the repair schemes so that the accessed packets at each helper node are consecutive. As shown in their Table~I, their codes achieve a lower average I/O cost ratio than previously known access-friendly constructions for the considered parameters.

Chee et al. \cite{chee2024repairing} introduced the skip-cost metric and constructed zigzag codes and fractional repetition (FR) codes with zero skip cost. Their zigzag-code construction achieves a rate of $1/2$. Subsequently, Zhang et al. \cite{zhang2026zigzag} proposed a framework for controlling skip cost in zigzag codes. Their constructions achieve zero skip cost with rates approaching $2/3$, as well as bounded per-helper skip cost with rates approaching $3/4$ and $4/5$, while preserving optimal access and optimal rebuilding. For FR codes, Yu et al. \cite{yu2026on} constructed zero-skip-cost generalized fractional repetition codes based on covering designs. They also established, non-constructively, that zero skip cost can be achieved without expansion for sufficiently large covering designs. More recently, Ma et al. \cite{ma2026access} constructed access-friendly MDS array codes supporting multiple repair degrees, providing flexibility in the number of helper nodes used for repair.

Vajha et al.~\cite{vajha2018clay} implemented Clay codes in Ceph. Ma et al.~\cite{ma2024repair} related the total number of repair I/O operations in Clay codes to the bit-flip count of a sub-chunk ordering and proved that a Gray ordering minimizes this total. Their G-Clay scheme preserves repair bandwidth and optimal access. In their Ceph experiments, G-Clay reduced overall single-chunk repair time by up to 43.6\% compared with conventional Clay codes.

Despite these developments, the skip-cost characteristics of existing MDS array codes are not yet fully understood. Moreover, the construction of zero-skip-cost MDS array codes with higher asymptotic rates remains of interest. These two aspects motivate the investigations presented in this paper.

\subsection{Our contributions}

We first ask how much common packet reordering at each helper node can reduce the worst-case per-helper skip cost when the read patterns are fixed. We then ask what rates can be achieved by constructing MDS array codes with zero-skip-cost systematic repair.

\begin{enumerate}
    \item \textbf{Skip-cost bounds for known read patterns.}
    For read patterns arising in several known MDS array codes, we prove worst-case per-helper skip-cost lower bounds that hold under every common packet ordering. We also give an explicit ordering that provides an upper bound on the minimum worst-case per-helper skip cost. For Construction~A of Zhang et al., we also determine the exact minimum average total skip cost over all common packet orderings.

    \item \textbf{A new zero-skip-cost construction.}
    Inspired by Zhang et al., we develop a grouping framework that potentially provides new constructions. At asymptotic rate $3/4$, our construction guarantees zero skip cost and the MDS property over a field of characteristic two whose size grows exponentially with the code length. For $M=4$, the rate-$3/4$ family attains the bound $k\le 3(N-k-1)$ in Proposition~\ref{prop-34}.
\end{enumerate}
\section{Preliminaries}

\subsection{MDS array codes}

We mainly follow the notation and framework of \cite{zhang2026zigzag}.
\begin{dfn}[Array codes]
Let $\mathbb{F}$ be a field, and let $N$, $k$, and $M$ be positive integers with $k\le N$. An $(N,k,M)$ array code $\mathcal C\subseteq\mathbb F^{M\times N}$ encodes $k$ information blocks of $M$ symbols each. Each codeword is an array $(\mathbf b^{(1)},\ldots,\mathbf b^{(N)})$, where the column $\mathbf b^{(j)}\in\mathbb F^M$ contains the symbols stored in node $j$.

The code is specified by a $kM\times NM$ generator matrix $\mathbf{G}$ partitioned into $N$ column blocks as
$$
\mathbf{G}=(\mathbf{G}_1,\mathbf{G}_2,\ldots,\mathbf{G}_N)=\begin{pmatrix}
\mathbf{G}_{1,1} & \mathbf{G}_{1,2} & \cdots & \mathbf{G}_{1,N}\\
\mathbf{G}_{2,1} & \mathbf{G}_{2,2} & \cdots & \mathbf{G}_{2,N}\\
\vdots & \vdots & \ddots & \vdots\\
\mathbf{G}_{k,1} & \mathbf{G}_{k,2} & \cdots & \mathbf{G}_{k,N}\end{pmatrix},
$$
where each block $\mathbf{G}_{i,j}\in\mathbb{F}^{M\times M}$ for $i\in [k]$ and $j\in [N]$, so that
$$
\mathcal C=\left\{\bigl(\mathbf G_1^\top\mathbf m,\ldots,\mathbf G_N^\top\mathbf m\bigr):\mathbf m\in\mathbb F^{kM}\right\},
$$
where $$\mathbf{m}=\begin{pmatrix}
\mathbf{m}^{(1)}\\\mathbf{m}^{(2)}\\\vdots\\\mathbf{m}^{(k)}\end{pmatrix}\in\mathbb{F}^{kM}$$ is a message vector, written as a column vector, which represents a file with $kM$ symbols split into $k$ parts $\mathbf{m}^{(i)}\in\mathbb{F}^M$ of $M$ symbols each.

Throughout this work, array codes $\mathcal{C}$ are assumed to be \emph{systematic}, i.e., for all $i\in [k]$, node $i$ stores the original message $\mathbf{m}^{(i)}$, or equivalently, $\mathbf{G}_{i,j}=\begin{cases}\mathbf{I}, & i=j,\\\mathbf{0}, & i\ne j\end{cases}$ for all $i,j\in [k]$. Nodes in $[k]$ are called \emph{systematic nodes}, whereas nodes in $[N]\setminus[k]$ are called \emph{parity nodes}. We will also write $\mathbf{G}^\top_{j,k+i}=\mathbf{A}_{i,j}$, so a codeword $\mathbf{b}=(\mathbf{b}^{(1)},\mathbf{b}^{(2)},\ldots,\mathbf{b}^{(N)})$ of a systematic array code $\mathcal{C}$ satisfies
$$
\mathbf{b}^{(k+i)}=\sum_{j=1}^k \mathbf{A}_{i,j}\mathbf{b}^{(j)}.
$$

The code $\mathcal{C}$ is called \emph{maximum distance separable}, or \emph{MDS} for short, if every $kM\times kM$ submatrix of $\mathbf{G}$ formed by selecting any $k$ block columns has full rank. Equivalently, the original file can be recovered from any $k$ out of the $N$ nodes.
\end{dfn}

In this paper, we follow \cite{wang2012long} and consider array codes with \emph{optimal repair}. We focus on the repair of systematic nodes using $d=k+1$ helper nodes. In particular, an optimal repair scheme for a systematic node $i\in[k]$ consists of a set of helper nodes
\[
\mathcal{H}_i
=[k]\setminus\{i\}
\sqcup\{k+j_1,k+j_2\},
\]
where $j_1,j_2\in[N-k]$ are distinct, together with a collection of $M/2\times M$ repair matrices
\[
\{\mathbf{S}_{i,j}:j\in\mathcal{H}_i\}.
\]
Each helper node $j$ transmits the vector
$\mathbf{S}_{i,j}\mathbf{b}^{(j)}$, consisting of $M/2$ symbols. Hence, the total repair bandwidth is
$
dM/2,
$
which meets the cut-set bound for $d=k+1$.

The repair matrices are required to satisfy the following \emph{subspace property}:
\begin{enumerate}
\item $\rspan \mathbf{S}_{i,j}=\rspan \mathbf{S}_{i,k+j_\nu}\mathbf{A}_{j_\nu,j}$ for every $j\in[k]\setminus\{i\}$ and $\nu\in[2]$;
\item $\sum_{\nu\in[2]} \rspan(\mathbf{S}_{i,k+j_{\nu}}\mathbf{A}_{j_{\nu},i})=\mathbb{F}^M$.
\end{enumerate}
The subspace conditions are necessary and sufficient for optimal repair \cite{wang2012long}.
To see why these conditions guarantee repair, observe that the helper nodes provide the vectors
$\mathbf{S}_{i,j}\mathbf{b}^{(j)}$ for all $j\in\mathcal{H}_i$.
By the first condition, for every $j\in[k]\setminus\{i\}$, the vector
\[
\mathbf{S}_{i,k+j_\nu}\mathbf{A}_{j_\nu,j}
\mathbf{b}^{(j)}
\]
can be obtained from $\mathbf{S}_{i,j}\mathbf{b}^{(j)}$ by a suitable linear transformation. Consequently, using the downloaded information, we can compute
\[
\begin{aligned}
\mathbf{S}_{i,k+j_\nu}\mathbf{A}_{j_\nu,i}
\mathbf{b}^{(i)}
={}&
\mathbf{S}_{i,k+j_\nu}\mathbf{b}^{(k+j_\nu)}\\
&-\sum_{j\in[k]\setminus\{i\}}
\mathbf{S}_{i,k+j_\nu}\mathbf{A}_{j_\nu,j}
\mathbf{b}^{(j)},
\end{aligned}
\]
for $\nu\in[2]$.
By the second condition, the two resulting vectors together determine
$\mathbf{b}^{(i)}$, and hence the failed node can be exactly reconstructed.

Throughout this paper, we further assume that the repair schemes have \emph{constant repair matrices}, i.e.,
\[
\mathbf{S}_{i,j}=\mathbf{S}_i
\qquad\text{for all }j\in\mathcal{H}_i.
\]
Moreover, since the subspace property is preserved when all repair matrices of a given failed node are left-multiplied by the same invertible matrix, we may assume that each $\mathbf{S}_i$ is in reduced row echelon form.

The \emph{read} $R_i$ of a repair matrix $\mathbf{S}_i$ is defined as the set of indices of its nonzero columns:
\[
R_i=\{j\in[M]:\text{the $j$-th column of }\mathbf{S}_i
\text{ is nonzero}\}.
\]
Thus, $R_i$ describes the positions of the packets accessed at each helper node when repairing systematic node $i$.

Tamo et al. also considered array codes with \emph{optimal update}, meaning that when an information packet is updated, only that packet and one packet in each parity node need to be updated. For a systematic array code, this property requires every matrix $\mathbf{A}_{i,j}$ to have column weight one. Since these matrices are invertible, they must be \emph{monomial matrices}, i.e., products of permutation matrices and invertible diagonal matrices. In the zigzag construction of Tamo et al., the blocks $\mathbf A_{2,j}$ are monomial matrices of this form.

Zhang et al. \cite{zhang2026zigzag} relaxed the MSR assumption to construct zigzag codes with smaller subpacketization levels. In this paper, we further relax the optimal-update assumption in order to obtain codes with higher rates.

\subsection{Skip cost}
The contiguity of reads at each helper node can be measured by its \emph{skip cost}, as defined below.
\begin{dfn}[Skip cost]
Let $R=\{i_1,i_2,\ldots,i_t\}\subseteq[M]$, with $i_1<i_2<\cdots<i_t$, be the set of packet positions accessed at a helper node during repair.
We define the \emph{skip cost} of $R$ to be
$$
\cost(R)=i_t-i_1-(t-1).
$$
In other words, the skip cost counts the number of unaccessed positions between the first and last accessed packets. The skip cost of a subset of $[M]$ is zero if and only if its elements are consecutive, i.e., it is an interval of integers.

We say a repair scheme has \emph{skip cost $\sigma$}
if, for every systematic node $b$, the scheme assigns a collection of helper nodes $H$ and corresponding reads $R_h$ for $h\in H$ such that $b$ can be recovered after reading packets $R_h$ at each node $h$, and the total skip cost is at most $\sigma$, i.e.,
$$
\sum_{h\in H} \cost(R_h)\le\sigma.
$$ 
\end{dfn}
For a fixed repair scheme and packet ordering, the \emph{worst-case per-helper skip cost} is
\[
\max_{i\in[k]}\max_{h\in\mathcal H_i}\cost(R_{i,h}),
\]
where $\mathcal H_i$ is the helper set for systematic node $i$ and $R_{i,h}$ is the set of positions read at helper $h$ during that repair. This maximum is distinct from the total skip cost of a repair, which sums over its helpers.

Zero skip cost is automatically achieved for codes like Hadamard codes \cite{papailiopoulos2011repair}, where each helper reads all its packets:

\begin{exampl}Let $\mathbb{F}_q$ be a finite field of size $q\geq 2k+3$ with $\operatorname{char}(\mathbb{F}_q)\ne 2$, and let $M=2^k$. Define
\[
\mathbf{X}_i=
\mathbf{I}_{2^{i-1}}\otimes
\operatorname{diag}\left(
\mathbf{I}_{M/2^i},
-\mathbf{I}_{M/2^i}
\right),
\qquad i\in[k].
\]
Let $\mathbf{1}_M$ be the column vector of length $M$ whose entries are all $1$. Then the vectors
\[
\prod_{i=1}^{k}\mathbf{X}_i^{x_i}\mathbf{1}_M,
\qquad x_i\in\{0,1\},
\]
form the columns of a Hadamard matrix of order $M$, denoted by $\mathbf{H}_M$.

For each $i\in[k]$, let $\mathbf{V}_i$ be the submatrix of $\mathbf{H}_M$ formed by the columns
\[
\prod_{\substack{s=1\\s\ne i}}^{k}
\mathbf{X}_s^{x_s}\mathbf{1}_M,
\qquad x_s\in\{0,1\}.
\]
Then $\mathbf{V}_i$ is an $M\times M/2$ matrix, and
\[
\mathbf{S}_i=\mathbf{V}_i^\top
\]
is the repair matrix of systematic node $i$ in the scheme of \cite{papailiopoulos2011repair}.

In this scheme, although only $M/2$ symbols are transmitted by each helper node when repairing a systematic node, thereby achieving the cut-set bound, all $M$ packets at each helper node are accessed. Thus, the skip cost is zero, but this comes at the cost of accessing the entire contents of each helper node.

\end{exampl}
It is therefore important to consider both the amount of data accessed during repair and the contiguity of the accessed packets.

At subpacketization $M=r=n-k$, a repair scheme has zero skip cost if it reads either a single packet or all $M$ packets at each helper. Both reads are contiguous, although reading all $M$ packets can increase the I/O cost. Several small-subpacketization schemes discussed in the related work achieve sequential access in this way.

Zhang et al.
\cite{zhang2026zigzag} constructed zigzag codes that
simultaneously achieve optimal access and small skip cost, 
while allowing the subpacketization level to be chosen 
independently of the numbers of systematic and parity nodes. 
In particular, their construction achieves zero skip cost 
with an asymptotic rate of $2/3$, and further provides 
constructions with bounded per-helper skip cost and asymptotic rates 
of $3/4$ and $4/5$. We describe their Construction A below, 
which illustrates how an appropriate ordering of the 
row-index group can be used to control the skip cost.

\begin{exampl}[Zhang et al.'s Construction A \cite{zhang2026zigzag}]
\label{ex:construction-a}

Let $\mathcal{G}=\mathbb{Z}_2^m$ be the row-index group, where
\[
M=|\mathcal{G}|=2^m.
\]
Fix an ordering
\[
\tau=(g_1,g_2,\ldots,g_M)
\]
of the elements of $\mathcal{G}$.

For any subset $H\subseteq\mathcal{G}$, define its corresponding set of packet positions under $\tau$ by
\[
R_\tau(H)=\{i\in[M]:g_i\in H\}.
\]
We use the skip cost defined above to measure the non-contiguity of these positions, and write
\[
\cost(H;\tau):=\cost(R_\tau(H)).
\]
For a subgroup $H$ of index two, define
\[
c(H;\tau)=
\min\left\{
\cost(H;\tau),
\cost(\mathcal{G}\setminus H;\tau)
\right\}.
\]
Thus, $c(H;\tau)$ is the minimum skip cost achievable by reading either $H$ or its complement.

The construction is based on the following framework. Let $t,s\geq 1$, and suppose there exist index-two subgroups $H_1,\ldots,H_t$ of $\mathcal{G}$ and elements $h_1,\ldots,h_t\in\mathcal{G}$ satisfying
\begin{equation}
h_i\in
\left(
\bigcap_{j\in[t]\setminus\{i\}}H_j
\right)\setminus H_i,
\qquad i\in[t],
\label{eq:zhang-subgroup-condition}
\end{equation}
and
\[
c(H_i;\tau)\leq\sigma,
\qquad i\in[t],
\]
for some nonnegative integer $\sigma$.

Then there exists a zigzag code with parameters
\[
(N,k,M)=(st+s+1,st,M)
\]
whose repair scheme has skip cost at most
\[
(k+1)\sigma.
\]

To construct the code, partition the $k=st$ systematic nodes into $s$ groups of size $t$:
\[
B_j=\{(j-1)t+1,\ldots,jt\},
\qquad j\in[s].
\]
There are $s+1$ parity nodes, with translation vectors chosen as follows. Let
\[
\boldsymbol{\delta}_0=(0,\ldots,0),
\]
and, for each $j\in[s]$, let $\boldsymbol{\delta}_j$ have entries $(h_1,\ldots,h_t)$ in the positions belonging to $B_j$ and zero elsewhere.

For $i\in\{0,\ldots,s\}$ and $j\in[k]$, the encoding block $\mathbf{A}_{i+1,j}$ is a nonzero scalar multiple of the permutation matrix induced by the translation $g\mapsto g+(\boldsymbol{\delta}_i)_j$. In particular, $\boldsymbol{\delta}_0$ gives the identity permutation in every block of the shared parity node. The scalars are chosen so that the resulting array code is MDS.

Consider the repair of systematic node $b=(j-1)t+i$, which occupies the $i$-th position in group $B_j$, where $i\in[t]$ and $j\in[s]$. The helper nodes consist of all the other $k-1$ systematic nodes and the two parity nodes indexed by $0$ and $j$.

Let $H_i^*$ be whichever of $H_i$ and $\mathcal{G}\setminus H_i$ has smaller skip cost under $\tau$. Every helper node reads the packets indexed by $H_i^*$, that is, the packet positions in $R_\tau(H_i^*)$.

Condition \eqref{eq:zhang-subgroup-condition} guarantees that the two parity nodes and the surviving systematic nodes satisfy the recovery conditions of the zigzag construction. Consequently, the failed node can be reconstructed.

Moreover, each of the $k+1$ helper nodes incurs the same skip cost:
\[
\cost(R_\tau(H_i^*))
=c(H_i;\tau)\leq\sigma.
\]
Summing over the helpers for node $b$ gives
\[
\sum_{h\in\mathcal{H}_b}\cost(R_{b,h})
=(k+1)c(H_i;\tau)
\leq(k+1)\sigma.
\]
Since this holds for every systematic node, the repair scheme has skip cost at most $(k+1)\sigma$.

Zhang et al. provided the following three explicit choices of orderings and subgroups, yielding different tradeoffs between the code rate and skip cost.

\begin{enumerate}
    \item[(i)] \textbf{Zero skip cost with asymptotic rate $2/3$.}

    Let $t=2$ and $m\geq 2$. Choose the lexicographic ordering of $\mathcal{G}$ and define
    \[
    H_1=\{x_1=0\},\qquad
    H_2=\{x_1=x_2\}.
    \]
    In this case, both $H_1$ and $\mathcal{G}\setminus H_2$ are consecutive intervals under the chosen ordering. Hence,
    \[
    c(H_1;\tau)=c(H_2;\tau)=0.
    \]
    The resulting code has parameters
    \[
    (N,k,M)=(3s+1,2s,2^m)
    \]
    and zero skip cost. Its asymptotic rate is
    \[
    \lim_{s\to\infty}\frac{k}{N}
    =\lim_{s\to\infty}\frac{2s}{3s+1}
    =\frac{2}{3}.
    \]

    \item[(ii)] \textbf{Bounded per-helper skip cost with asymptotic rate $3/4$.}

    Let $t=3$ and $m=3$, so that $\mathcal{G}=\mathbb{Z}_2^3$ and $M=8$. Choose the ordering
    \[
    \begin{aligned}
    \tau=(&000,001,010,011,\\
          &100,110,101,111)
    \end{aligned}
    \]
    and define
    \[
    H_1=\{x_1=0\},\;
    H_2=\{x_1=x_3\},\;
    H_3=\{x_1=x_2\}.
    \]
    These subgroups satisfy
    \[
    \begin{aligned}
    c(H_1;\tau)&=0,\\
    c(H_2;\tau)&=1,\\
    c(H_3;\tau)&=1.
    \end{aligned}
    \]
    Thus, we may take $\sigma=1$. The resulting code has parameters
    \[
    (N,k,M)=(4s+1,3s,8)
    \]
    and skip cost at most $k+1$. Its asymptotic rate is
    \[
    \lim_{s\to\infty}\frac{k}{N}
    =\lim_{s\to\infty}\frac{3s}{4s+1}
    =\frac{3}{4}.
    \]

    \item[(iii)] \textbf{Bounded per-helper skip cost with asymptotic rate $4/5$.}

    Let $t=4$ and $m=4$, so that $M=16$. Choose the ordering
    \[
    \begin{aligned}
    \tau=(&1000,1010,1100,1110,\\
          &0101,0011,1111,1011,\\
          &0100,0000,0001,0010,\\
          &1101,0110,0111,1001)
    \end{aligned}
    \]
    and define
    \[
    \begin{aligned}
    H_1&=\{x_1=x_2\},\\
    H_2&=\{x_1=x_3\},\\
    H_3&=\{x_1=x_4\},\\
    H_4&=\{x_1=0\}.
    \end{aligned}
    \]
    These subgroups satisfy
    \[
    \begin{aligned}
    c(H_1;\tau)&=3,\\
    c(H_2;\tau)&=2,\\
    c(H_3;\tau)&=2,\\
    c(H_4;\tau)&=3.
    \end{aligned}
    \]
    Thus, we may take $\sigma=3$. The resulting code has parameters
    \[
    (N,k,M)=(5s+1,4s,16)
    \]
    and skip cost at most $3(k+1)$. Its asymptotic rate is
    \[
    \lim_{s\to\infty}\frac{k}{N}
    =\lim_{s\to\infty}\frac{4s}{5s+1}
    =\frac{4}{5}.
    \]
\end{enumerate}

In summary, Construction A provides zero-skip-cost zigzag codes with asymptotic rate $2/3$, and constructions with bounded per-helper skip cost with asymptotic rates $3/4$ and $4/5$. The key idea is to control the skip cost of the subgroups through a suitable ordering of the row-index group, while the algebraic conditions on these subgroups guarantee the recovery of every systematic node. In (ii) and (iii), however, the per-helper skip-cost bounds of $1$ and $3$ are obtained at the small, fixed subpacketization levels $M=8$ and $M=16$, respectively.

\end{exampl}

A measure that captures another aspect of read fragmentation is the number of I/O operations, studied by Ma et al.~\cite{ma2024repair}. It counts the contiguous reads needed to retrieve the selected packets.

\begin{dfn}[Number of I/O operations]
For a nonempty read $R=\{i_1<\cdots<i_t\}\subseteq[M]$, let $S(R)$ be the number of maximal consecutive intervals in $R$. Under the convention that each interval is retrieved in one operation,
\[
S(R)=1+|\{j\in[t-1]:i_{j+1}-i_j>1\}|.
\]
\end{dfn}

Each gap contains at least one unread packet, so $\cost(R)\ge S(R)-1$. For example, $R=\{1,2,5,6,9\}$ requires three operations and has skip cost four. Even a read requiring only two operations can have large skip cost. For $M\ge5$, the read $R=\{1,2,M-1,M\}$ has skip cost $M-4$ but $S(R)=2$.

\section{Bounds on worst-case per-helper skip cost}
We study fixed read patterns in several existing repair schemes with constant repair matrices. We bound the minimum worst-case per-helper skip cost over all common packet orderings.

We first prove Conjecture 1 in \cite{zhang2026zigzag}.

\begin{prop}
With $c(H;\tau)$ as in Example~\ref{ex:construction-a}, if $t\ge 3$, no ordering $\tau$ of $\mathcal{G}=\mathbb{Z}_2^m$ and no collection of distinct index-two subgroups $H_1,\ldots,H_t$ satisfy $c(H_i;\tau)=0$ for every $i\in[t]$.
\end{prop}
\begin{proof}
Suppose such an ordering exists. For each $i$, choose $H_i^*$ to be $H_i$ or its complement so that $\cost(H_i^*;\tau)=0$. Since the subgroups $H_i$ are distinct, the affine hyperplanes $H_i^*$ are pairwise nonparallel. Thus $|H_i^*\cap H_j^*|=2^{m-2}$ whenever $i\ne j$.

Since the skip cost is zero, the corresponding read $I_i=R_\tau(H_i^*)$ is an interval of $2^{m-1}$ packet positions. Write $I_i=[a_i,a_i+2^{m-1}-1]$. Relabel three of the intervals so that $a_1<a_2<a_3$. The intersection sizes of $I_1$ with $I_2$ and of $I_2$ with $I_3$ give $a_2-a_1=a_3-a_2=2^{m-2}$. Consequently, $I_1$ and $I_3$ are disjoint, a contradiction.
\end{proof}

Next we relate skip cost to graph bandwidth. Let $A=(a_{i,j})_{i\in[M],j\in[t]}$ be an $M\times t$ binary matrix with no all-zero columns. Write $c_j:=\max\{i\in[M]:a_{i,j}=1\}-\min\{i\in[M]:a_{i,j}=1\}$ for the span of column $j$, i.e., the last position containing a $1$ minus the first such position. Set
$$
b(A):=\max_{j\in[t]} c_j.
$$
Let $S_M$ be the symmetric group on the $M$ rows of $A$. We want to know
$$
\beta(A):=\min_{\pi\in S_M} b(\pi(A)).
$$
For a scheme with constant repair matrices, set $a_{i,j}=1$ if and only if the $i$-th packet is read at each helper during the repair of node $j$. If each column has the same number of ones, subtracting that number from $\beta(A)+1$ gives the minimum worst-case per-helper skip cost over row orderings. The total skip cost of a single repair is the sum of the skip costs incurred by its helper nodes.

The quantity $\beta(A)$ is actually the \emph{graph bandwidth} of an associated graph \cite{chinn1982bandwidth}. This graph-theoretic quantity measures the separation of adjacent vertices in an ordering. Notice that it is distinct from \emph{repair bandwidth}, which measures the amount of data downloaded during repair.

\begin{dfn}
The bandwidth of a graph $G=(V,E)$, denoted by $\beta(G)$, is the minimum value of
$$
\max_{\{v_i,v_j\}\in E}|f(v_i)-f(v_j)|
$$
taken over all bijections $f\colon V\to [|V|]$, with bandwidth zero if $E$ is empty.
\end{dfn}

Let $G=(V,E)$ have one vertex per row of $A$, with two distinct vertices adjacent if their rows share a $1$ in some column. For the vertex ordering $f$ induced by the row order of $A$, we have $\max_{\{v_i,v_j\}\in E}|f(v_i)-f(v_j)|=b(A)$. Minimizing over all orderings gives $\beta(G)=\beta(A)$. Deleting all-zero rows cannot increase any column span, and appending them at the end preserves every span. Thus all-zero rows may be omitted when computing the bandwidth.

Each vertex of $G$ can also be represented by the support $S_{\mathbf a}\subseteq[t]$ of its corresponding binary row $\mathbf a$. Specifically,
$$
\mathbf{a}=(a_1,a_2,\ldots,a_t)\leftrightarrow S_\mathbf{a}=\{i\in [t]:a_i=1\}, 
$$
where distinct rows are adjacent precisely when their supports intersect.

The bandwidth of a graph can be studied by minimum cut, as proposed in \cite{povh2007copositive}. For a given graph $G=(V,E)$, let $(S_1,S_2,S_3)$ be a partition of $V$ with $|S_i|=m_i$ for $i=1,2,3$. Let $\operatorname{cut}(S_1,S_2)$ count the edges with one endpoint in $S_1$ and the other in $S_2$. The following theorem gives a lower bound on the bandwidth.
\begin{thm}[{\cite[Proposition 12]{povh2007copositive}}]
Let $G=(V,E)$ be a graph and $m_1+m_2+m_3=|V|$.
If there is a positive number $\alpha$ such that for any partition $(S_1,S_2,S_3)$ of $V$ with $|S_i|=m_i, i=1,2,3$, 
$$
\operatorname{cut}(S_1,S_2)\ge\alpha,
$$
then the bandwidth of $G$ is at least $m_3+\lceil\sqrt{2\alpha}\rceil-1$.
\end{thm}

The proof considers vertices with labels in $[m_1]$ and in $[m_1+m_3+1,m_1+m_2+m_3]$. This method motivates the following example.

\begin{exampl}
\label{ex-sp}
Let $\mathcal{C}$ be an $(n,k,M=s^p)$ MDS code, where $s\ge2$ and $p\ge1$ are integers, $d=k+s-1\le n-1$, and $w=sp\le k$. Suppose each node in $[w]$ admits linear optimal-access repair by reading and forwarding $\beta=s^{p-1}$ packets from each of any $d$ helpers. Let $\mathbf S_i$ be the repair matrix for node $i$, independent of both the helper and the helper set. After relabeling the $w$ nodes, we have, by \cite[Theorem IV.1]{balaji2022lower},
$$
\rspan \mathbf S_{ys+x+1} =\rspan\{\mathbf{e}_z : z\in[s^p], z_y=x\}
$$
for all $x\in[0,s-1], y\in[0,p-1]$ up to a permutation of $[M]$,
where $(z_0,\ldots,z_{p-1})$ is the $s$-ary representation of $z-1$,
and $\{\mathbf{e}_z : z\in[s^p]\}$ is the set of standard row basis vectors of $\mathbb{F}_q^M$.

We derive a skip-cost lower bound for this read structure. In this case, the corresponding matrix $A$ is given by
$$
\begin{aligned}
A&=(a_{i,j}),\\a_{i,j}&=\begin{cases}
1, & \text{if }i_y=x, j=ys+x+1,\\
0, & \text{otherwise},
\end{cases}\quad i\in[M], j\in[1,w].
\end{aligned}
$$
Label row $i$ by the $p$ base-$s$ digits of $i-1$ and fix any ordering of the rows. Exactly $(s-1)^p$ labels differ from the first row's label in every coordinate. Each of the remaining $s^p-(s-1)^p$ rows, including the first, agrees with the first row in some digit $x$ at some coordinate $y$. Both rows therefore have a $1$ in column $ys+x+1$. The last of these rows occurs at position $s^p-(s-1)^p$ or later, so a column in which it shares a $1$ with the first row has span at least $s^p-(s-1)^p-1$. This holds for every ordering, giving $\beta(A)\ge s^p-(s-1)^p-1$.
Since each column contains $s^{p-1}$ ones, subtracting $s^{p-1}-1$ from the span bound shows that the minimum worst-case per-helper skip cost over common row orderings is at least
\[
s^p-(s-1)^p-s^{p-1}.
\]
\end{exampl}

For each coordinate $y$, the read patterns in this example form a family of parallel hyperplanes $z_y=x$, one for each digit $x$. We now assume $s=2$, so the two hyperplanes for coordinate $y$ are $z_y=0$ and $z_y=1$. How does the bound change if we delete some of the systematic nodes? We first study the special case in which exactly one of the two systematic nodes associated with each coordinate is retained. Relabeling the two digits in each coordinate if necessary, we may take the retained value to be $1$. Writing $m=p$ for the number of coordinates, the resulting matrix $A$ has all $2^m$ binary strings of length $m$ as its rows. Corollary~\ref{cor:retained-node-bound} also allows both nodes to be retained in some coordinates.

\begin{prop}
\label{prop:binary-bandwidth}
If $A$ is a $2^m\times m$ 0-1 matrix whose rows are all the elements of $\{0,1\}^m$, then
$$
\beta(A)\ge 2^m-2^{\frac{m+1}2}
$$
if $m$ is odd, and
$$
\beta(A)\ge 2^m-2^{\frac{m}2}-2^{\frac{m}2-1}
$$
if $m$ is even.
\end{prop}
The proof uses the following two obvious lemmas whose proofs are omitted.
\begin{lemma}
Let $\mathcal{F}_1$ and $\mathcal{F}_2$ be families of nonempty subsets of $[m]$. There exist $S_1\in\mathcal{F}_1$ and $S_2\in\mathcal{F}_2$ such that $S_1\cap S_2\ne\varnothing$ if and only if
$$
\left(\bigcup_{S\in\mathcal{F}_1} S\right)\cap
\left(\bigcup_{S'\in\mathcal{F}_2} S'\right)\ne\varnothing.
$$
\end{lemma}
\begin{lemma}
Let $\mathcal{F}$ be a family of nonempty subsets of $[m]$. If $|\mathcal{F}|\ge 2^i$ for some $i=0,1,\ldots,m-1$, then $\left|\bigcup_{S\in\mathcal{F}} S\right|\ge i+1$.
\end{lemma}

\begin{proof}[Proof of Proposition~\ref{prop:binary-bandwidth}]
Omit the all-zero row. For an arbitrary ordering of the remaining $2^m-1$ rows, let $\mathcal{F}_1$ and $\mathcal{F}_2$ correspond to the first $L$ and last $R$ rows, respectively. If $m$ is odd, take $L=R=2^{(m-1)/2}$. If $m$ is even, take $L=2^{m/2}$ and $R=2^{m/2-1}$. For $m=1,2$ the stated lower bound is immediate; otherwise the first $L$ rows and the last $R$ rows do not overlap.

In either case the second lemma implies that the two unions have total size at least $m+1$. They therefore intersect, and the first lemma gives two supports, one in $\mathcal{F}_1$ and one in $\mathcal{F}_2$, that intersect. The corresponding rows therefore share a $1$ in some coordinate. Their positions differ by at least $2^m-L-R$. Substituting the corresponding values of $L$ and $R$ gives the stated bounds.
\end{proof}

For an upper bound, we construct a matrix $M'_m$ whose rows are the nonzero binary strings of length $m$ in a specified order. In this construction, we write the rows in square brackets, from top to bottom. For example,
\[
M'_2=[10,11,01]=\begin{pmatrix}1&0\\1&1\\0&1\end{pmatrix}.
\]
Start with $M'_1=[1]$. For $m\ge2$, set $p=\lfloor m/2\rfloor$ and $q=\lceil m/2\rceil$. Let $(u,v)$ denote the concatenation of a $p$-bit string $u$ and a $q$-bit string $v$. The ordered list of rows of $M'_m$ consists of the following three consecutive groups.
\begin{enumerate}
\item $(u,0)$, where $u$ runs through $M'_p$ in order and $0$ denotes the all-zero suffix of length $q$.
\item $(u,v)$. Write $M'_p=[u_1,\ldots,u_L]$ and $M'_q=[v_1,\ldots,v_R]$, where $L=2^p-1$ and $R=2^q-1$. This group consists of $L$ consecutive subgroups of $R$ rows each. For each $i\in[L]$, the rows of the $i$-th subgroup are $[(u_i,v_1),\ldots,(u_i,v_R)]$, in that order.
\item $(0,v)$, where $v$ runs through $M'_q$ in order and $0$ denotes the all-zero prefix of length $p$.
\end{enumerate}
Together, the three groups contain each nonzero string of length $m$ exactly once. Appending the all-zero row to $M'_m$ gives the read-pattern matrix in the chosen order.

Define $c_2=3$, $c_3=4$, and, for $m\ge 4$, set $c_m=c_q+2^p-1$. Notice that the sequence $c_m$ is strictly increasing and that $c_j\le 2^{j-1}$ for $j\ge3$. To see the first property, start with $c_2<c_3<c_4=6$. For $r\ge2$, the recurrence gives
\[
c_{2r+1}-c_{2r}=c_{r+1}-c_r,\qquad
c_{2r+2}-c_{2r+1}=2^r.
\]
By induction, $c_{r+1}-c_r>0$, and hence $c_{2r+1}>c_{2r}$. The second identity gives $c_{2r+2}>c_{2r+1}$ since $2^r>0$. For the second property, start with $c_3=4$ and $c_4=6$. For $j\ge5$, put $u=\lceil j/2\rceil$ and $v=\lfloor j/2\rfloor$. Since $2^{u-1}+2^v-1\le 2^{j-1}$, the recurrence gives
\[
c_j-2^{j-1}\le c_u-2^{u-1}.
\]
Iterating this inequality reduces the index to $3$ or $4$, where the difference is nonpositive.

Now we prove by induction that $b(M'_m)\le b_m:=2^m-c_m$ for $m\ge 2$. Notice that for $m=2,3$, the column spans are $1,1$ and $3,4,4$, respectively. Thus the bound holds in both base cases:
\[
b(M'_2)=1=2^2-c_2=b_2,\qquad b(M'_3)=4=2^3-c_3=b_3.
\]

For $m=4$, the four column spans are $8,10,10,10$, so the bound is again attained: $b(M'_4)=10=2^4-c_4$.

For the induction step ($m\ge 4$), write $L=2^p-1$ and $R=2^q-1$.

In a right-block column, the first $1$ occurs in the first copy of $M'_q$ in group~2), and the last occurs in the copy of $M'_q$ in group~3). The starts of these two copies are $LR$ rows apart, so the column span is at most $LR+b(M'_q)$. By the induction hypothesis and the definition of $c_m$,
\[
\begin{aligned}
LR+b(M'_q)
&\le (2^p-1)(2^q-1)+2^q-c_q\\
&=2^m-(c_q+2^p-1)=2^m-c_m.
\end{aligned}
\]

For a left-block column, let $f$ and $\ell$ be the first and last positions of a $1$ in $M'_p$. Its span in $M'_m$ is $L+\ell R-f$. If $\ell<L$, this is at most $2^m-2^{q+1}$. The bound above and $c_2=3$ give $c_q\le 2^q$ and hence $c_m\le 2^{q+1}$, so the desired estimate follows. If $\ell=L$, the column must be the last column, since the last row of $M'_p$ has a single $1$ in its last position. In that column $f\ge c_p-1$: this holds for $p=2,3$, and the initial group shifts the first occurrence in the right block by exactly $2^{\lfloor p/2\rfloor}-1$ at each recursive step. The span is therefore $2^m-2^q-f$. If $p=q$, this is at most $2^m-2^q-c_p+1=2^m-c_m$. For $q=p+1$, it follows from $c_q\le 2^{q-1}$ established above. This completes the proof that $b(M'_m)\le b_m$.

Since $c_m$ is increasing, $c_m\ge c_{\lfloor m/2\rfloor}+2^{\lfloor m/2\rfloor}-1$ for $m\ge4$. Iterating down to $2$ or $3$ and using $c_2,c_3\ge2$ gives
\[
\beta(M'_m)\le 2^m-\sum_{i=1}^{\lfloor\log_2 m\rfloor+1}
2^{\lfloor m/2^i\rfloor}+\lfloor\log_2 m\rfloor.
\]

For $m\ge2$, this ordering gives the following upper bound on the minimum worst-case per-helper skip cost $S_{\min}$:
\[
\begin{aligned}
S_{\min}
&\le 2^{m-1}+1-c_m\\
&\le 2^{m-1}+1+\lfloor\log_2 m\rfloor
-\sum_{i=1}^{\lfloor\log_2 m\rfloor+1}2^{\lfloor m/2^i\rfloor}.
\end{aligned}
\]
Here the conversion from span to skip cost subtracts $2^{m-1}-1$. For $m=1$, the skip cost is zero. These bounds apply to the corresponding binary read patterns in \cite{wang2012long,li2024msr,ma2024repair}.

We next consider the subgroup read patterns of \cite[Lemma~5]{zhang2026zigzag}.
 Let $H_1, H_2,\ldots, H_t$ be $t$ index-two subgroups of $\mathcal{G}=\mathbb{Z}_2^m$, and $\left(\bigcap_{j\ne i} H_j\right)\setminus H_i\ne\varnothing$ for all $i$.
For $g\in\mathcal{G}$, define its support by
\[
I(g):=\{i\in[t]:g\in H_i\}.
\]
As $g$ ranges over $\mathcal{G}$, these supports form a multiset of subsets of $[t]$.
\begin{lemma}
If $V\subset\mathbb{Z}_2^m$ is a subspace, $H\subset\mathbb{Z}_2^m$ is a subspace of codimension 1, and $V\not\subset H$, then $\dim(V\cap H)=\dim V-1$.
\end{lemma}
\begin{cor}
For any $S\subseteq[t]$ with $|S|=s$, $\dim\bigcap_{i\in S}H_i=m-s$.
\end{cor}
\begin{cor}
Each subset of $[t]$ occurs as $I(g)$ with multiplicity $2^{m-t}$.
\end{cor}
We apply the endpoint argument from the proof of Proposition~\ref{prop:binary-bandwidth} to a matrix in which each support occurs with multiplicity.
\begin{thm}
\label{thm:repeated-support-bound}
Let $H_1,\ldots,H_t$ satisfy the preceding subgroup condition, with $t\ge3$. Let $A$ be their $2^m\times t$ incidence matrix, with any subset of its columns complemented. Set $r=2^{m-t}$, $a=\lfloor(t-1)/2\rfloor$, and $b=\lceil(t-1)/2\rceil$. Then
\[
\beta(A)\ge 2^m-r(2^a+2^b-1)-1.
\]
The minimum worst-case per-helper skip cost, optimized over row orderings and independent choices of column complements, is at least
\[
2^{m-1}-r(2^a+2^b-1).
\]
\end{thm}
\begin{proof}
Complementing the chosen columns adds the same vector in $\mathbb Z_2^t$ to every row, so every support still occurs exactly $r$ times. Omit the $r$ all-zero rows. In an arbitrary ordering of the remaining $2^m-r$ rows, take the first $L=r(2^a-1)+1$ and the last $R=r(2^b-1)+1$ rows. Any family whose union has size at most $a$ contains at most $r(2^a-1)$ nonempty supports counted with multiplicity. Thus the union of the first segment has size at least $a+1$; likewise, the union of the last segment has size at least $b+1$.

Since $a+b+2=t+1$, the two unions intersect. Hence some row in the first segment and some row in the last share a $1$ in a column. Their positions differ by at least $(2^m-r)-L-R+1$, giving the stated bandwidth bound. Finally, $a,b\le t-2$ for $t\ge3$, so $r(2^a+2^b-1)+1\le 2^{m-1}$. In particular the two segments used above are disjoint.

\end{proof}

In the binary case, each bit position $y$ in the binary row label $(z_0,\ldots,z_{p-1})$ determines the two hyperplanes $z_y=0$ and $z_y=1$. Example~\ref{ex-sp} keeps both systematic nodes associated with each pair, whereas Proposition~\ref{prop:binary-bandwidth} keeps only one. We now consider the intermediate case in which both nodes are retained for some pairs and only one for the others.

\begin{cor}
\label{cor:retained-node-bound}
Consider the binary case of Example~\ref{ex-sp}, and retain both systematic nodes for each of $a$ bit positions in the row label and one systematic node for each of the remaining $b$ bit positions, where $p=a+b\ge1$. Keep the original $2^p$ packet positions and the retained nodes' read patterns. Set $u=\lfloor(p-1)/2\rfloor$ and $v=\lceil(p-1)/2\rceil$. If $a\ge1$, the minimum worst-case per-helper skip cost over common row orderings is at least
\[
\max\{2^p-2^b-1,\;2^p-2^u-2^v\}-2^{p-1}+1.
\]
If $a=0$, the same bound holds with only the second term inside the maximum.
\end{cor}
\begin{proof}
By relabeling the row coordinates, we may assume the retained patterns include $z_y=0$ for every coordinate $y$. Fix any common row ordering. If $a\ge1$, exactly $2^b$ rows disagree with the first row in all $a$ coordinates for which both patterns are retained. Every other row shares a retained read pattern with the first row. Hence some retained column has span at least $2^p-2^b-1$.

Next, consider only the $p$ columns associated with $z_y=0$. The rows of this submatrix are all binary strings of length $p$, each occurring once. The binary bandwidth bound above therefore gives a span of at least $2^p-2^u-2^v$ in some retained column. Both bounds apply to the same ordering, so we may take their maximum before minimizing over orderings. Each retained column contains $2^{p-1}$ ones; subtracting $2^{p-1}-1$ converts the span bound to the claimed bound.
\end{proof}

\begin{remark}
\label{rem:repair-io}
We now consider the repair I/O of Construction~A. Let $Z_i$ and $O_i$ count the $0$-runs and $1$-runs in column $i$ of its read-pattern matrix, where each $1$-run corresponds to one I/O operation. Keeping only one occurrence of each $t$-bit row cannot increase either run count in any column. The remaining rows form an ordering of all $t$-bit strings, so Ma et al.'s bound~\cite{ma2024repair} gives $\sum_{i=1}^t(Z_i+O_i)\ge 2^t+t-1$ for the original matrix. Since $Z_i-O_i\le1$ in every column,
\[
2\sum_{i=1}^t O_i\ge\sum_{i=1}^t(Z_i+O_i)-t\ge 2^t-1.
\]
Thus the I/O count, summed over one helper per repair type, is at least $2^{t-1}$. Summing instead over all systematic-node failures and their helpers gives the lower bound $s(k+1)2^{t-1}$. The lower bound is attained by listing the distinct rows in binary reflected Gray order, placing identical rows consecutively, and choosing, for each repair type $i$, whichever of $H_i$ and its complement gives fewer runs as the read set. However, an ordering and choice of read sets that minimize repair I/O need not minimize skip cost.
\end{remark}

\section{Minimum average skip cost of systematic-node repair}
\label{sec:average-skip-cost}
For a common packet ordering $\tau$, let $T_i(\tau)$ denote the total skip cost over the helpers repairing systematic node $i$. To minimize the average $k^{-1}\sum_{i=1}^k T_i(\tau)$ for Construction~A, we first determine the minimum sum of the column spans in its read-pattern matrix.

\begin{thm}
\label{thm:sum-column-spans}
Arrange $r$ copies of each nonzero binary vector of length $m$ in an arbitrary order, where $m,r\ge1$. Let $s_i$ and $u_i$ be the first and last positions of a $1$ in column $i$. Over all row orderings,
\[
\min\sum_{i=1}^m(u_i-s_i)
=r\left[\left(m-\frac53\right)2^m+\frac m2+\delta_m\right]-m,
\qquad
\delta_m=\begin{cases}5/3,&m\text{ even},\\11/6,&m\text{ odd}\end{cases}.
\]
\end{thm}
\begin{proof}
Write $n=r(2^m-1)$ for the number of rows. In column $i$, there are $p_i=s_i-1$ zeros before the first $1$ and $q_i=n-u_i$ zeros after the last $1$. We call these the leading and trailing zeros, respectively. Since $u_i-s_i=n-1-(p_i+q_i)$, minimizing the sum of the column spans is equivalent to maximizing $\sum_i(p_i+q_i)$.

Each column contains only $h=r(2^{m-1}-1)$ zeros in total, so $p_i,q_i\le h$. Thus all leading zeros lie in the first $h$ rows (the top part), and all trailing zeros lie in the last $h$ rows (the bottom part). These two parts are disjoint because $n=2h+r$.

Since relabeling the columns preserves $\sum_i(p_i+q_i)$, we may assume without loss of generality that
\[
0=p_1\le p_2\le\cdots\le p_m,
\]
and set $A_j=\{1,\ldots,j\}$. With these column labels, choose a permutation $\pi$ such that
\[
0=q_{\pi(1)}\le q_{\pi(2)}\le\cdots\le q_{\pi(m)},
\]
and set $B_j=\{\pi(1),\ldots,\pi(j)\}$. Since the first and last rows each contain a $1$, we have $p_1=q_{\pi(1)}=0$. If $p_i=p_{i+1}$ for some $i$, the two columns may be placed in either order. Likewise, columns with equal $q_i$ may be ordered arbitrarily in the second list. The final upper bound uses only $|A_j\cap B_j|\ge\max(0,2j-m)$, which holds for any two subsets of $[m]$ of size $j$. The two orders give filtrations of $[m]$, each adding one column index at a time:
\[
\begin{aligned}
\varnothing=A_0&\subsetneq A_1\subsetneq\cdots\subsetneq A_m=[m],\\
\varnothing=B_0&\subsetneq B_1\subsetneq\cdots\subsetneq B_m=[m].
\end{aligned}
\]

We now count $\sum_i(p_i+q_i)$ by rows, counting leading zeros from the top and trailing zeros from the bottom.

For the $d$-th row from the top ($1\le d\le h$), the set of columns in which a $1$ has appeared in the first $d$ rows is $C_d=\{i:p_i<d\}=A_{|C_d|}$. If $p_i=p_{i+1}$, columns $i$ and $i+1$ have their first $1$ in the same row. They enter $C_d$ together, so $C_d$ never equals the intermediate set $A_i$. The other $m-|C_d|$ columns contribute a leading zero in this row, so its contribution is exactly
\[
m-|C_d|=\lvert\{j:0\le j<m,\ C_d\subseteq A_j\}\rvert.
\]
Similarly, for the $d$-th row from the bottom, use $D_d=\{i:q_i<d\}$ and the sets $B_j$ to count the trailing zeros. Summing over the rows and then grouping the contributions by $j$ gives
\[
\begin{aligned}
\sum_{i=1}^m(p_i+q_i)
={}&\sum_{j=0}^{m-1}\lvert\{d\in[h]:C_d\subseteq A_j\}\rvert\\
 &+\sum_{j=0}^{m-1}\lvert\{d\in[h]:D_d\subseteq B_j\}\rvert.
\end{aligned}
\]

For each row, let its support $X$ be the set of columns in which that row has a $1$. Group the rows by their support, and for each nonempty $X\subseteq[m]$ let
\[
a(X)=\max X,\qquad b(X)=\max_{x\in X}\pi^{-1}(x).
\]
These are the first indices at which $A_j$ and $B_j$, respectively, contain $X$. Let $\rho(X)=\min\{a(X),b(X)\}$ be the least $j$ such that $X\subseteq A_j$ or $X\subseteq B_j$.

For a row in the top part with support $X$, we have $X\subseteq C_d$. Counting all $A_j$ containing $X$ therefore gives an upper bound of $m-a(X)$ on the number of leading zeros in that row. Even when $p_i=p_{i+1}<d$ for some $i$, this upper bound remains valid. In that case $i+1\in C_d\setminus A_i$, so if $X\subseteq A_i$, counting by $X$ includes the extra set $A_i$. Similarly, a row in the bottom part with support $X$ contributes at most $m-b(X)$ trailing zeros. Since the two parts are disjoint and rows between them contribute zero, each copy of $X$ contributes at most $\max\{m-a(X),m-b(X)\}=m-\rho(X)$ zeros to the sum. Summing over all copies gives
\[
\sum_i(p_i+q_i)
\le r\sum_{\varnothing\ne X\subseteq[m]}
       (m-\rho(X)).
\]

To evaluate this sum, use $\rho(X)=a(X)+b(X)-\max\{a(X),b(X)\}$.

Let $F_i=2^{|A_i\cap B_i|}-1$ count the nonempty subsets of $A_i\cap B_i$. These are precisely the supports with $\max\{a(X),b(X)\}\le i$. Grouping by the value of this maximum gives
\[
\sum_X \max\{a(X),b(X)\}=\sum_{i=1}^m i(F_i-F_{i-1}).
\]
Standard Abel summation, with $F_0=0$ and $F_m=2^m-1$, gives
\[
\sum_{i=1}^m i(F_i-F_{i-1})
=m(2^m-1)-\sum_{j=0}^{m-1}F_j.
\]
There are $2^j-1$ nonempty supports with $a(X)\le j$, namely the nonempty subsets of $A_j$. Likewise, the supports with $b(X)\le j$ are the $2^j-1$ nonempty subsets of $B_j$. Applying the same identity to these two sums and substituting yields
\[
\begin{aligned}
\sum_X(m-\rho(X))
&=\sum_{j=0}^{m-1}\bigl[2(2^j-1)-F_j\bigr]\\
&=\sum_{j=0}^{m-1}\bigl(2^{j+1}-2^{|A_j\cap B_j|}-1\bigr).
\end{aligned}
\]
Since $|A_j\cap B_j|\ge\max(0,2j-m)$, we obtain
\[
\sum_i(p_i+q_i)\le rD_m,\qquad
D_m=\sum_{j=0}^{m-1}(2^{j+1}-2^{\max(0,2j-m)}-1).
\]

A straightforward calculation gives $D_m=\tfrac53\,2^m-\tfrac32m-\delta_m$. Substituting this value into $m(n-1)-rD_m$ gives the stated lower bound on the sum of spans.

To attain the lower bound, take $A_j$ to be the first $j$ coordinates and $B_j$ the last $j$ coordinates, which gives $|A_j\cap B_j|=\max(0,2j-m)$ for every $j$. Place each row at the first level $j=\rho(X)$ at which its support is contained in $A_j$ or $B_j$. Use the $A_j$ level if $X\subseteq A_j$ and the $B_j$ level otherwise, placing rows with $\rho(X)=m$ in the middle. The $A_j$ levels run in increasing $j$ from the top toward the middle, and the $B_j$ levels run in increasing $j$ from the bottom toward the middle. Rows within each level may appear in any order. Every row at level $j$ thus contributes at least $m-j$ leading or trailing zeros, attaining the bound.
\end{proof}

\begin{cor}
\label{cor:average-construction-a}
In Construction~A of Example~\ref{ex:construction-a}, let $t$ denote the number of repair types and $M$ the subpacketization level. The minimum average total skip cost of a systematic-node repair is
\[
\min_\tau\frac1k\sum_{i=1}^k T_i(\tau)
=\frac{k+1}{t}\,\frac{M}{2^t}
\left[\left(\frac t2-\frac53\right)2^t+\frac t2+\delta_t\right],
\]
where $\delta_t$ is as in Theorem~\ref{thm:sum-column-spans}.
\end{cor}
\begin{proof}
Each $t$-bit membership vector occurs $r=M/2^t$ times. Complementing any columns preserves this multiset, so every choice of repair sides gives the same minimum over orderings. Deleting all-zero rows can only decrease column spans, and reinserting them at one end preserves every span. We may thus apply Theorem~\ref{thm:sum-column-spans} with $m=t$. Each column contains $r2^{t-1}$ ones, so its skip cost is its span minus $r2^{t-1}-1$. Subtracting this quantity for each of the $t$ columns gives the minimum sum of the per-helper costs over the repair types. Each type accounts for $1/t$ of the systematic nodes, and each of its $k+1$ helpers incurs the same cost.
\end{proof}

\section{Zero-skip-cost repair at rate $3/4$}
\label{sec:rate-three-quarters}
Zhang et al. give a zero-skip-cost zigzag construction with asymptotic rate $2/3$. Their construction in effect provides a general framework for grouping systematic nodes, using one shared parity node and one parity node per group, and separating the repair conditions from the choice of MDS coefficients. In this section, we use this framework to construct a family of MDS array codes with zero-skip-cost systematic repair and asymptotic rate $3/4$.

\subsection{A toy example}
\label{ss-toy}
As a toy example, we construct a $(5,3,4)$ code generated by $\mathbf{G}$, where
$$
\mathbf{G}^\top=\begin{pmatrix}
\mathbf{I}_4 & \mathbf{0} & \mathbf{0} \\
\mathbf{0} & \mathbf{I}_4 & \mathbf{0} \\
\mathbf{0} & \mathbf{0} & \mathbf{I}_4 \\
\mathbf{I}_4 & \mathbf{I}_4 & \mathbf{I}_4 \\
\mathbf{A}_1 & \mathbf{A}_2 & \mathbf{A}_3
\end{pmatrix}
$$
and $\mathbf{A}_1=\begin{pmatrix} 1 & 0 & 0 & 1\\ 0 & 1 & 1 & 0\\ 0 & 0 & 1 & 0\\ 0 & 0 & 0 & 1\end{pmatrix}$, $\mathbf{A}_2=\begin{pmatrix} 0 & 1 & 0 & 0\\ 1 & 0 & 0 & 0\\ 0 & 0 & 0 & 1\\ 0 & 0 & 1 & 0\end{pmatrix}$, $\mathbf{A}_3=\begin{pmatrix} 1 & 0 & 0 & 0\\ 0 & 1 & 0 & 0\\ 0 & 1 & 1 & 0\\ 1 & 0 & 0 & 1\end{pmatrix}$. 

Let $\mathbf{S}_1=(\mathbf{I}_2,\mathbf{0}_{2\times 2})$, $\mathbf{S}_2=\begin{pmatrix}0 & 1 & 0 & 0\\0&0&1&0\end{pmatrix}$, $\mathbf{S}_3=(\mathbf{0}_{2\times 2},\mathbf{I}_2)$ be the repair matrices for nodes 1, 2, and 3, respectively. These matrices satisfy the subspace property and illustrate zero-skip-cost systematic repair. This particular coefficient choice is not MDS: $\mathbf A_1-\mathbf A_2$ is block upper triangular with singular diagonal blocks. We defer the choice of coefficients that ensure the MDS property to Subsection~\ref{ss:mds-coefficients}.

We now show that three is the maximum number of systematic nodes this two-parity layout can support under the zero-skip-cost rebuilding assumptions below.

Let $M$ be a positive integer such that $4\mid M$, and suppose a $(k+2,k,M)$ code is generated by $\mathbf{G}$ with
$$
\mathbf{G}^\top=\begin{pmatrix}
\mathbf{I}_{M} & \mathbf{0} & \cdots & \mathbf{0} \\
\mathbf{0} & \mathbf{I}_{M} & \cdots & \mathbf{0} \\
\vdots & \vdots & \ddots & \mathbf{0} \\
\mathbf{0} & \mathbf{0} & \cdots & \mathbf{I}_{M} \\
\mathbf{I}_{M} & \mathbf{I}_{M} & \cdots & \mathbf{I}_{M} \\
\mathbf{A}_{11} & \mathbf{A}_{12} & \cdots & \mathbf{A}_{1k} \\
\end{pmatrix}
$$
and constant repair matrices $\mathbf S_1,\ldots,\mathbf S_k$ satisfying the subspace property. Suppose the scheme has zero skip cost and achieves optimal rebuilding, so each $\mathbf S_i$ has exactly $M/2$ nonzero columns. We prove the following bounds.
\begin{enumerate}
\item With optimal update, $k\le 2$.
\item In general, $k\le 3$.
\end{enumerate}

Suppose this code has zero skip cost and $k\ge 3$. Each read $R_i$ of the repair matrices $\mathbf{S}_i$ is an interval of length $M/2$:
$$
R_i=[a_i,a_i+M/2-1]\subset [M].
$$
Since we have assumed that $\mathbf{S}_i$ is in reduced row echelon form, $$
\mathbf{S}_i=(\mathbf{0}_{(M/2)\times(a_i-1)},\mathbf{I}_{M/2},\mathbf{0}_{(M/2)\times(M/2-a_i+1)}).
$$
Relabel the systematic nodes so that $a_1\le a_2\le \cdots\le a_k$.
Consider $\mathbf{A}_{1i}$. By the subspace property,
$$
\rspan \mathbf{S}_j\mathbf{A}_{1i}=\rspan\mathbf{S}_j
$$
for $j\ne i$ and
$$
\rspan\mathbf{S}_i+\rspan\mathbf{S}_i\mathbf{A}_{1i}=\mathbb{F}^M.
$$
Write $\mathbf A_{1i}[P,Q]$ for the submatrix with row set $P$ and column set $Q$. By the first equation, for $j\ne i$ the rows indexed by $R_j$ are supported on $R_j$, and $\mathbf A_{1i}[R_j,R_j]$ is nonsingular. By the second equation, $U_i=\mathbf A_{1i}[R_i,[M]\setminus R_i]$ is nonsingular.

For $i<k$, let $\Delta=a_{i+1}-a_i$. Since $0\le\Delta\le M/2$, the intervals $R_i$ and $R_{i+1}$ overlap in $M/2-\Delta$ positions. The corresponding rows of $U_i$ are supported on the $\Delta$ columns in $R_{i+1}\setminus R_i$. Their linear independence gives $M/2-\Delta\le\Delta$, so consecutive starting positions differ by at least $M/4$. All starts lie between $1$ and $M/2+1$, which gives $k\le 3$.

Now assume optimal update. If $k=3$, the spacing bound forces $a_1=1$, $a_2=M/4+1$, and $a_3=M/2+1$. Thus $R_3=[M]\setminus R_1$.
Both $\mathbf A_{11}[R_1,R_3]=U_1$ and $\mathbf A_{11}[R_3,R_3]$ are nonsingular. Each column indexed by $R_3$ therefore has a nonzero entry in each of the disjoint row sets $R_1$ and $R_3$, contradicting the column weight of one required by optimal update. Hence $k\le 2$.
\subsection{The grouping framework}
Inspired by Construction~A of Zhang et al.\ (Example~\ref{ex:construction-a}), we present a grouping framework that builds an $(st+s+1,st,M)$ array code from a $(t+2,t,M)$ prototype, separating the repair conditions from the choice of coefficients for the MDS property.
Start with a $(t+2,t,M)$ array code with repair matrices $\{\mathbf S_i\}$ and generator matrix $\mathbf G$ satisfying
$$
\mathbf{G}^\top=\begin{pmatrix}
\mathbf{I}_M & \mathbf{0} & \cdots & \mathbf{0} \\
\mathbf{0} & \mathbf{I}_M & \cdots & \mathbf{0} \\
\vdots & \vdots & \ddots & \vdots \\
\mathbf{0} & \mathbf{0} & \cdots & \mathbf{I}_M \\
\mathbf{A}_{0,1} & \mathbf{A}_{0,2} & \cdots & \mathbf{A}_{0,t} \\
\mathbf{A}_{1,1} & \mathbf{A}_{1,2} & \cdots & \mathbf{A}_{1,t}
\end{pmatrix}.
$$
We assume this is a \emph{parametrized} code: $\mathbf{A}_{i,j}=\mathbf{A}_{i,j}(x)$ is a function from some parameter set $\Lambda$ to $\mathbb{F}^{M\times M}$ such that the subspace property is satisfied for any values of $\lambda,\mu\in\Lambda$:
\begin{enumerate}
\item $\rspan \mathbf{S}_j=\rspan \mathbf{S}_j\mathbf{A}_{i,\ell}(\lambda)$ for $i\in\{0,1\}$ and $j,\ell\in[t]$, except when $i=1$ and $j=\ell$;
\item $\rspan \mathbf{S}_i\mathbf{A}_{0,i}(\lambda)+\rspan \mathbf{S}_i\mathbf{A}_{1,i}(\mu)=\mathbb{F}^M$.
\end{enumerate}
Notice that in (1) we add the requirement that $\rspan \mathbf{S}_i=\rspan \mathbf{S}_i\mathbf{A}_{0,i}(\lambda)$. Then we can construct an $(st+s+1,st,M)$ code as follows:

The generator matrix $\mathbf{G}$ of our code is defined to be
\[
\mathbf{G}^\top=\begin{pmatrix}
\mathbf{I}_{M} & \mathbf{0} & \cdots & \mathbf{0} \\
\mathbf{0} & \mathbf{I}_{M} & \cdots & \mathbf{0} \\
\vdots & \vdots & \ddots & \mathbf{0} \\
\mathbf{0} & \mathbf{0} & \cdots & \mathbf{I}_{M} \\
\mathbf{A}_{01} & \mathbf{A}_{02} & \cdots & \mathbf{A}_{0k} \\
\mathbf{A}_{11} & \mathbf{A}_{12} & \cdots & \mathbf{A}_{1k} \\
\mathbf{A}_{21} & \mathbf{A}_{22} & \cdots & \mathbf{A}_{2k} \\
\vdots & \vdots & \ddots & \vdots \\
\mathbf{A}_{s1} & \mathbf{A}_{s2} & \cdots & \mathbf{A}_{sk}
\end{pmatrix},
\]
where, for a systematic column $j=t(g-1)+u$ with $g\in[s]$ and $u\in[t]$, the parity row assigned to group $g$ uses $\mathbf{A}_{1,u}$, while all other parity rows, including the shared parity row, use $\mathbf{A}_{0,u}$. With a separate parameter $\lambda_{i,j}\in\Lambda$ for each block, this assignment is
\[
\mathbf{A}_{ij}=
\begin{cases}
\mathbf{A}_{1,u}(\lambda_{i,j}), & i=g,\\
\mathbf{A}_{0,u}(\lambda_{i,j}), & i\ne g,
\end{cases}
\qquad i\in\{0,\ldots,s\}.
\]

To repair systematic node $j=t(g-1)+u$, use $\mathbf S_u$ at all surviving systematic nodes and at the parity nodes in rows $0$ and $g$. Condition~(1) gives $\rspan(\mathbf S_u\mathbf A_{i\ell})=\rspan\mathbf S_u$ for $i\in\{0,g\}$ and $\ell\ne j$: any block of type $\mathbf A_{1,v}$ in those columns has $v\ne u$. For the failed column, condition~(2) gives
\[
\rspan(\mathbf S_u\mathbf A_{0j})
+\rspan(\mathbf S_u\mathbf A_{gj})=\mathbb F^M.
\]
Thus the subspace property holds.

The grouping framework guarantees the repair conditions. The MDS property does not follow automatically. We leave the parameters free so that they can be chosen, when possible, to make the resulting code MDS. In Construction~A (Example~\ref{ex:construction-a}), Zhang et al.\ use Cauchy determinants to ensure the MDS property.
\subsection{Our construction}
\label{ss:mds-coefficients}
We adopt the strategy above, and construct an $(N=4s+1, k=3s, M=4m)$ MDS code over a finite field $\mathbb{F}$ with characteristic 2 as follows:

Let $\mathbf{J}=\begin{pmatrix} \mathbf{0} & \mathbf{I}_m\\ \mathbf{I}_m & 0\end{pmatrix}$, and
\begin{flalign*}
&\mathbf{A}_0(x_{00},x_{01},x_{10},x_{11})=\begin{pmatrix}
x_{00}\mathbf{I}_{2m} & \mathbf{0}\\ \mathbf{0} & x_{11}\mathbf{I}_{2m}
\end{pmatrix}, \\
&\mathbf{A}_1(x_{00},x_{01},x_{10},x_{11})=\begin{pmatrix} x_{00}\mathbf{I}_{2m} & x_{01}\mathbf{J} \\ \mathbf{0} & x_{11}\mathbf{I}_{2m}\end{pmatrix},\\
&\mathbf{A}_2(x_{00},x_{01},x_{10},x_{11})=\begin{pmatrix} x_{00}\mathbf{J} & \mathbf{0}\\\mathbf{0} & x_{11}\mathbf{J}\end{pmatrix},\\
&\mathbf{A}_3(x_{00},x_{01},x_{10},x_{11})=\begin{pmatrix} x_{00}\mathbf{I}_{2m} & \mathbf{0}\\ x_{10}\mathbf{J} & x_{11}\mathbf{I}_{2m}\end{pmatrix},
\end{flalign*}
where $x_{00},x_{01},x_{10},x_{11}$ take values in $\mathbb{F}^\times$. The repair matrices are chosen as $\mathbf{S}_1=(\mathbf{I}_{2m},\mathbf{0})$, $\mathbf{S}_2=\begin{pmatrix}\mathbf{0} & \mathbf{I}_m & \mathbf{0} & \mathbf{0}\\\mathbf{0}&\mathbf{0}&\mathbf{I}_m&\mathbf{0}\end{pmatrix}$, $\mathbf{S}_3=(\mathbf{0},\mathbf{I}_{2m})$. It is easy to verify that if $\mathbf{A}_{0,i}=\mathbf{A}_0, \mathbf{A}_{1,1}=\mathbf{A}_1,\mathbf{A}_{1,2}=\mathbf{A}_2,
\mathbf{A}_{1,3}=\mathbf{A}_3$, then the subspace property holds for every choice of nonzero parameters.

Let $\{\gamma_{u,v,w}:u\in[0,s],v\in[3s],w\in\{00,01,10,11\}\}$ be the coefficients, which will be determined later. The transpose of the generator matrix is
\[
\mathbf{G}^\top=\begin{pmatrix}
\mathbf{I}_{4m} & \mathbf{0} & \cdots & \mathbf{0} \\
\mathbf{0} & \mathbf{I}_{4m} & \cdots & \mathbf{0} \\
\vdots & \vdots & \ddots & \mathbf{0} \\
\mathbf{0} & \mathbf{0} & \cdots & \mathbf{I}_{4m} \\
\mathbf{A}_{01} & \mathbf{A}_{02} & \cdots & \mathbf{A}_{0k} \\
\mathbf{A}_{11} & \mathbf{A}_{12} & \cdots & \mathbf{A}_{1k} \\
\mathbf{A}_{21} & \mathbf{A}_{22} & \cdots & \mathbf{A}_{2k} \\
\vdots & \vdots & \ddots & \vdots \\
\mathbf{A}_{s1} & \mathbf{A}_{s2} & \cdots & \mathbf{A}_{sk}
\end{pmatrix},
\]
where $\boldsymbol{\gamma}_{i,j}=(\gamma_{i,j,00},\gamma_{i,j,01},\gamma_{i,j,10},\gamma_{i,j,11})$. For a systematic column $j=3(g-1)+u$ with $g\in[s]$ and $u\in[3]$, set
\[
\mathbf{A}_{ij}=\begin{cases}
\mathbf{A}_u(\boldsymbol{\gamma}_{i,j}), & i=g,\\
\mathbf{A}_0(\boldsymbol{\gamma}_{i,j}), & i\ne g
\end{cases}.
\]
It remains to choose the coefficients $\gamma_{u,v,w}$ so that every selection of $k$ block rows of $\mathbf{G}^\top$ is nonsingular. The repair scheme above then gives optimal rebuilding with zero skip cost for every systematic node.

We use the following theorem in \cite{zhang2026zigzag}.
\begin{thm}
\label{thm-blockdet}
Let $\mathcal{R}$ be a commutative ring of characteristic 2, and let $\mathbf{G}$ be a $k\times k$ block matrix with blocks $\mathbf{A}_{i,j}\in\mathcal{R}^{n\times n}$. If the blocks commute pairwise, then
$$
\det(\mathbf{G})=\det\left(\sum_{\pi\in S_k} \mathbf{A}_{1,\pi(1)}\mathbf{A}_{2,\pi(2)}\cdots \mathbf{A}_{k,\pi(k)}\right).
$$
\end{thm}
Although $\mathbf{A}_1$ and $\mathbf{A}_3$ need not commute, $\mathbf{J}$ always commutes with $\mathbf{I}$ and $\mathbf{O}$, and the product of several copies of $\mathbf{I}$ and $\mathbf{J}$ is either $\mathbf{I}$ or $\mathbf{J}$. The key is that when we use Theorem \ref{thm-blockdet}, we work with blocks of size $(2m)\times (2m)$ rather than $(4m)\times (4m)$. 

Let $\mathbf{H}$ be the square submatrix of $\mathbf{G}^\top$ obtained by selecting $h\le k$ systematic block rows and $k-h$ parity block rows. By permuting block rows and columns and eliminating the entries below the selected systematic identity blocks, we obtain
\[
\begin{pmatrix}
\mathbf{I}_{hM} & \mathbf{0}\\
\mathbf{0} & \mathbf{H}'
\end{pmatrix},
\qquad
\mathbf{H}'=(\mathbf{A}_{j_a,s_b})_{a,b\in[k-h]},
\]
for some $\{j_1,j_2,\ldots,j_{k-h}\}\subset [0,s], \{s_1,s_2,\ldots,s_{k-h}\}\subset [1,k]$ with $j_1<j_2<\cdots<j_{k-h}, s_1<s_2<\cdots<s_{k-h}$. By Theorem \ref{thm-blockdet}, we see $\mathbf{H}'$ as a $2(k-h)\times 2(k-h)$ block matrix, with block size $(2m)\times(2m)$ and calculate that
\begin{multline*}
\det(\mathbf{H})=\det(\mathbf{H}')=\det(a\mathbf{I}+b\mathbf{J})\\=\det\begin{pmatrix}a\mathbf{I}_m & b\mathbf{I}_m\\ b\mathbf{I}_m & a\mathbf{I}_m\end{pmatrix}=\det((a^2+b^2)\mathbf{I}_m)=(a+b)^{2m},
\end{multline*}
where $a$ is the coefficient of $\mathbf{I}_{2m}$ in the expansion of Theorem~\ref{thm-blockdet} and $b$ is that of $\mathbf{J}$.

It remains to determine $a+b$.
Consider the ring homomorphism
\[
\varphi\colon \mathbb F[\mathbf J]\longrightarrow\mathbb F,
\qquad a\mathbf I_{2m}+b\mathbf J\longmapsto a+b.
\]
Under the isomorphism $\mathbb F[\mathbf J]\cong\mathbb F[x]/(x^2+1)$, this is evaluation at $x=1$, which is well defined in characteristic two since $1^2+1=0$. Applying $\varphi$ to the small blocks of $\mathbf H'$ gives a scalar matrix $B$ that satisfies $\det B=a+b$.

For example, if $\mathbf H'$ consists of a single $\mathbf A_3$ block, then the scalar image of this block is
\[
\begin{pmatrix}
x_{00}\mathbf I_{2m} & \mathbf 0\\
x_{10}\mathbf J & x_{11}\mathbf I_{2m}
\end{pmatrix}
\longmapsto
B=\begin{pmatrix}
x_{00} & 0\\
x_{10} & x_{11}
\end{pmatrix}.
\]
Thus each $(2m)\times(2m)$ block becomes one scalar entry, and zero blocks remain zero.

 It therefore suffices to make every such $B$ nonsingular.
Each selected parity row and systematic column contributes two scalar indices to $B$, labeled $0$ and $1$ by their positions in the corresponding $2\times2$ scalar block. Reorder the rows by listing all indices labeled $0$ first and then all indices labeled $1$, preserving the original order within each group. Reorder the columns in the same way. The resulting matrix has the form
\[
\widetilde B=\begin{pmatrix}
B_{00} & B_{01}\\
B_{10} & B_{11}
\end{pmatrix}.
\]

\emph{Diagonal coefficients.}
Choose the coefficients that populate $B_{00}$ and $B_{11}$ from two $(s+1)\times k$ Cauchy matrices, one for each $\varepsilon\in\{0,1\}$:
\[
\gamma_{i,j,\varepsilon\varepsilon}
  =(\alpha_{i,\varepsilon}-\beta_{j,\varepsilon})^{-1},
\quad i\in[0,s],\quad j\in[k].
\]
For each $\varepsilon$, the $s+1$ row parameters $\alpha_{0,\varepsilon},\ldots,\alpha_{s,\varepsilon}$ and the $k$ column parameters $\beta_{1,\varepsilon},\ldots,\beta_{k,\varepsilon}$ must be pairwise distinct, giving $s+1+k=N$ distinct parameters, while no distinctness condition is imposed between the two parameter sets corresponding to $\varepsilon=0,1$. With this choice, $B_{00}$ and $B_{11}$ are square submatrices of the two Cauchy matrices and are therefore nonsingular.

\emph{Upper-right coefficients.}
Only $\mathbf A_1$ uses an upper-right coefficient. For each $g\in[s]$, choose $\gamma_{g,3g-2,01}$ arbitrarily in $\mathbb F^\times$.

\emph{Lower-left coefficients.}
The remaining task is to choose the entries of $B_{10}$. Evaluating all lower-left coefficients at zero makes each reordered $B$ block upper triangular with two nonsingular Cauchy diagonal blocks, giving the base case for induction.

Only blocks of type $\mathbf A_3$ contribute potentially nonzero entries to $B_{10}$, and each parity row contains at most one such block. Thus each row of $B_{10}$ has at most one potentially nonzero entry. Leave the coefficient $\gamma_{g,3g,10}$ of each $\mathbf A_3$ block, $g\in[s]$, undetermined and determine the coefficients one at a time. At each step, evaluate all the other undetermined coefficients at zero. If the current coefficient is $x=\gamma_{g,3g,10}$, split its column in each affected scalar matrix $B$ into the column with $x$ replaced by zero and the column with $x$ in that position and zeros elsewhere. By linearity of the determinant in this column, $\det B=D_0+xD_1$, where $D_0$ is the determinant with $x$ replaced by zero and $D_1$ does not depend on $x$.

The induction hypothesis is that every $B$ is nonsingular when the coefficients already chosen retain their assigned values and all unchosen coefficients are set to zero. Thus $D_0\ne0$, because it is the determinant at $x=0$. It therefore suffices to count the submatrices that contain the current $\mathbf A_3$ block, with the previously chosen coefficients fixed and the remaining undetermined coefficients set to zero. Each such submatrix rules out at most one value of $x$. A $k$-node selection gives such a submatrix exactly when it includes the corresponding parity node and omits the corresponding systematic node. The other $k-1$ nodes can be selected from the remaining $N-2$ nodes, giving $\binom{N-2}{k-1}$ selections. Including the exclusion of zero, the construction therefore works in characteristic two whenever
\[
|\mathbb F|\ge N,\qquad |\mathbb F|>1+\binom{N-2}{k-1}.
\]
For $N=4s+1$ and $k=3s$, this gives a sufficient field size of $O(2^{H_2(1/4)N}/\sqrt N)$, where $H_2$ is binary entropy.

To obtain a smaller sufficient field size, we can omit the third systematic node in each group, thereby removing all $\mathbf A_3$ blocks. The reordered matrices are then block upper triangular, so the Cauchy diagonal blocks suffice to ensure the MDS property over a field of size linear in the code length. The asymptotic rate, however, drops to $2/3$; this restriction therefore provides no rate improvement over Zhang et al.'s zero-skip-cost construction.

Retaining the third systematic node in only a fraction of the groups yields intermediate asymptotic rates between $2/3$ and $3/4$.
It remains open whether the rate-$3/4$ construction can be realized over substantially smaller fields, in particular over fields whose size grows linearly with the code length. 

The following proposition shows that the asymptotic rate of $3/4$ is optimal when $M=4$ under the stated repair assumptions.

\begin{prop}
\label{prop-34}
Let $M=4$, and let $\mathcal C$ be a systematic $(n,k,M)$ array code
with optimal repair. Suppose each systematic node $i$
is assigned a set of $k+1$ helper nodes
$\mathcal{H}_i=([k]\setminus\{i\})\cup\{k+j_{i,1}, k+j_{i,2}\}$ and a repair matrix $\mathbf{S}_i$ satisfying the subspace property.
Assume that this repair scheme has optimal access and zero skip cost, with all helpers for a given failed node using the same repair matrix $\mathbf S_i$. Then
$k\le 3(n-k-1)$. 
\end{prop}
\begin{proof}
Since $M=4$ and $d=k+1$, optimal repair requires two downloaded symbols per helper, and optimal access means that each helper reads exactly two packet positions. Zero skip cost makes the two positions consecutive. Up to a change of basis in the downloaded symbols, the common repair matrix is therefore one of
$\mathbf{T}_1=(\mathbf{I}_{2},\mathbf{0})$, $\mathbf{T}_2=\begin{pmatrix}0 & 1 & 0 & 0\\0&0&1&0\end{pmatrix}$, $\mathbf{T}_3=(\mathbf{0},\mathbf{I}_{2})$.

Suppose a node $i$ can be repaired by $\mathbf{T}_v$ and nodes $[k]\setminus\{i\}$ and $k+j_1, k+j_2$.
For each parity helper $k+j_\ell$, $\ell\in[2]$, the alignment condition gives $\rspan(\mathbf{T}_v\mathbf{A}_{j_\ell,j})=\rspan\mathbf{T}_v$ for every $j\in[k]\setminus\{i\}$. The two parity row spaces for the failed node $i$ must instead span $\mathbb F^4$. If another node $i'\ne i$ used the same repair matrix and the same two parity helpers, alignment for $i'$ would force both parity row spaces for column $i$ to equal $\rspan\mathbf{T}_v$, contradicting the recovery condition for $i$.

Now fix $\mathbf{T}_v$. We construct a labelled graph $(V,E)$, where $V=[n]\setminus[k]$ is the set of all parity nodes, and if there is a node $i$ repaired by $\mathbf{T}_v$, $k+j_1,k+j_2\in V$, there is an edge $\{k+j_1,k+j_2\}\in E$ which is labelled with $i$.
The preceding argument shows that no two nodes give the same edge.
Suppose the graph contains a cycle, and fix an edge on it with label $i$. Each other edge on the cycle has a different label. For such an edge, the interference-alignment condition for its repair forces both of its parity endpoints to satisfy $\rspan(\mathbf{T}_v\mathbf{A}_{j,i})=\rspan\mathbf{T}_v$. The remaining edges of the cycle form a path between the endpoints of edge $i$, so both endpoints satisfy this equality. Their row spaces therefore cannot span $\mathbb{F}^4$, contrary to the recovery condition for node $i$.

The graph is therefore a forest, and $|E|\le |V|-1=n-k-1$. Each edge represents one systematic node assigned to $\mathbf{T}_v$. Summing over the three possible repair matrices gives $k\le 3(n-k-1)$ and hence $k/n<3/4$.
\end{proof}
\section{Discussion and conclusion}
Zhang et al.~\cite{zhang2026zigzag} asked how rate, repair-fragmentation ratio, subpacketization, and field size trade off beyond the MSR setting. We address a related question about skip cost: for several existing read patterns, we show that the worst-case per-helper skip cost remains substantial under every common packet ordering. For Construction~A of Zhang et al., we also determine the minimum average total skip cost over all common packet orderings. A broader question remains open: when both the code and the repair scheme can be chosen subject to constraints on rate, subpacketization, field size, and repair efficiency, what nontrivial lower bounds can be established on the total skip cost?

Separately, applying our grouping framework yields MDS array codes that achieve optimal rebuilding and zero skip cost at asymptotic rate $3/4$, matching the upper bound for $M=4$ under the assumptions of Proposition~\ref{prop-34}. Its restriction retains a linear field-size bound at rate $2/3$. Reducing the sufficient field size at rate $3/4$ remains open.

Table~\ref{tab-known} compares selected zero-skip-cost schemes for single-node repair. For RTGE, zero skip cost is attained when $\tau=1$. Here $N$ is the code length, $k$ the number of systematic nodes, $M$ the subpacketization, $d$ the number of helpers, and $\gamma$ the total number of symbols downloaded from all helpers for one repair. We write $\gamma^*(d)$ for the cut-set lower bound. The field column gives asymptotic upper bounds on a sufficient field size as $N$ grows. For HTEC, RTGE, and LZ, $r=N-k$ is fixed, and for RTGE, $\tau$ is also fixed. The bandwidth guarantees for HTEC, CDKLZ (A), ZKD, and our construction concern systematic-node repair. RTGE and LZ cover every node. WHLBZZW, ZKD, and our construction all use fields of characteristic two.

For the three-group WHLBZZW scheme, the average download over all $n=k+2$ failures is $B^*(3)/n$ \cite[Thm.~4 and Sec.~IV]{wu2021achievable}, where
\[
B^*(3)=\min_{\substack{\ell_1+\ell_2+\ell_3=n\\ \ell_1\le\ell_2}}
\bigl(2n(n-1)-\ell_1(\ell_2+1)-\ell_2(n-\ell_2)-\ell_3(n-\ell_3)\bigr),
\]
and $\ell_1,\ell_2,\ell_3$ are the positive integer group sizes.

\begin{table*}
\begin{tabular}{l||l|l|p{4em}|p{10em}|l|p{9em}|l}
\hline\hline
Scheme & $N$ & $k$ & $M$ & Sufficient field size & $d$ & $\gamma$ & Ref\\\hline
HTEC & $n$ & $n-r$ & $r$ & $O(N^r)$ & $n-1$ & $\le n-1+(r-1)\lceil k/r\rceil$ & \cite{kralevska2018hashtag}\\
RTGE & $n$ & $n-r$ & $r^\tau$ & $O(N^{(r-1)M+1})$ & $n-1$ & $\le (1+1/\tau)\gamma^*(d)$ & \cite{rawat2018mds}\\
WHLBZZW (3 groups) & $k+2$ & $k$ & $2$ & $O(N)$ & $n-1$ & $B^*(3)/n$ (avg.) & \cite{wu2021achievable}\\
LZ & $n$ & $n-r$ & $r^2$ & $O(N)$ for $r=2$, $O(N^{1+r(r^2-1)/2})$ for $r>2$ & $n-1$ & $\le r(n-1)+r(r-1)\lfloor n/(r+1)\rfloor$ & \cite{liu2024family}\\
CDKLZ (A) & $2(m+1)$ & $m+1$ & $2^m$ ($m\ge2$) & $O(2^{3N/2}/\sqrt N)$ & $k+1$ & $\gamma^*(d)$ & \cite{chee2024repairing}\\
ZKD & $3s+1$ & $2s$ & $2^m$ ($m\ge2$) & $O(N)$ & $k+1$ & $\gamma^*(d)$ & \cite{zhang2026zigzag}\\
This work & $4s+1$ & $3s$ & $4m$ & $O(2^{H_2(1/4)N}/\sqrt N)$ & $k+1$ & $\gamma^*(d)$ &\\
\hline\hline
\end{tabular}
\centering
\caption{Comparison of single-node repair schemes}
\label{tab-known}
\end{table*}

For LZ, Theorems~3 and~4 of \cite{liu2024family} give the field-size choices $q_{\mathrm{LZ}}=p^e\ge pn/3$ for $r=2$ with $e>1$, and $q_{\mathrm{LZ}}=p^{1+r(r^2-1)/2}$ for $r>2$ with prime $p\ge n$. The bandwidth bound follows from Remark~1: at most $\lfloor n/(r+1)\rfloor$ of the $n-1$ helpers transfer all $r^2$ symbols, and each other helper transfers $r$ symbols.
 
For HTEC, $q\ge rM\binom Nr$ suffices. For RTGE, Construction~16 and Theorem~7 of \cite{rawat2018mds} use $1\le\tau<\lceil N/r\rceil$ and allow $q=q_0^{(r-1)M+1}$ with a prime power $q_0\ge N+1$ of order $N$. For ZKD, $q\ge N$ suffices. For our construction, a field of characteristic two and size $q\ge 2+\binom{4s-1}{s}$ suffices.

For CDKLZ (A), a field of size $q\ge 1+M\binom{2k-2}{k-1}$ suffices. To see this, consider the determinant product used to prove the MDS property in \cite{chee2024repairing}. A scalar coefficient in one parity block appears in at most $\binom{2k-2}{k-1}$ recovery determinants, each of degree at most $M$ in that coefficient. Each determinant is a nonzero polynomial, since its square block minor can be specialized to a block diagonal matrix of permutation blocks. The product is therefore nonzero and has individual degrees less than $q$ for this choice of field size.

Increasing subpacketization may offer another way to reduce skip cost. As shown in \cite{balaji2022lower}, small subpacketization can constrain the structure of repair subspaces. Whether relaxing that constraint can yield lower skip cost remains open in the setting considered here.
\section*{Acknowledgements}
The authors thank Jie Li for clarifying several concepts and Sihuang Hu for his research advice.

\bibliographystyle{IEEEtrans}
\bibliography{skipcost}
\appendices
\section{Field size for the three-group WHLBZZW scheme}
For the three-group construction in \cite[Eq.~(24)]{wu2021achievable}, the following choice of coefficients gives average download $B^*(3)/N$ over a field of linear size.
\begin{prop}
Over a finite field $\mathbb{F}$ of characteristic $2$ and size $O(N)$, one can choose $N$ distinct elements $\beta_1,\beta_2,\ldots,\beta_N=1$ such that
\[
(\beta_i+\beta_j)^2\ne (\beta_i+1)\beta_j
\]
for all distinct $i,j\in[N]$.
\end{prop}
\begin{proof}
Let $\mathbb{F}$ be a finite field of characteristic $2$ with $|\mathbb{F}|>5(N-1)$. We select the distinct elements $\beta_1,\beta_2,\ldots,\beta_N$ by induction. First set $\beta_N=1$. Suppose that $\beta_{N-i+1},\beta_{N-i+2},\ldots,\beta_N$ are chosen. The choice of $\beta_{N-i}$ must satisfy the following $3i$ constraints: 
\begin{enumerate}
\item $\beta_{N-i}\ne \beta_{N-i+j}, j=1,2,\ldots,i$; 
\item $(\beta_{N-i}+\beta_{N-i+j})^2\ne (\beta_{N-i}+1)\beta_{N-i+j}, j=1,2,\ldots,i$;
\item $(\beta_{N-i}+\beta_{N-i+j})^2\ne (\beta_{N-i+j}+1)\beta_{N-i}, j=1,2,\ldots,i$.
\end{enumerate}
The equations $(x+\beta_{N-i+j})^2=(x+1)\beta_{N-i+j}$ and $(x+\beta_{N-i+j})^2=(\beta_{N-i+j}+1)x$ are quadratic in $x$, so each has at most two roots in $\mathbb{F}$. Since $|\mathbb{F}|>5(N-1)\ge 5i$, there exists an element $\beta_{N-i}\in \mathbb{F}$ satisfying all the constraints. So the field size for WHLBZZW can be chosen as $O(N)$.
\end{proof}
\end{document}